\documentclass[11pt, letterpaper]{article}
\usepackage[T1]{fontenc}
\usepackage[margin=1in]{geometry}
\usepackage[left]{lineno}

\usepackage{amsmath,amssymb}
\usepackage{xspace}
\usepackage{microtype}
\usepackage{amsthm}
\usepackage[dvipsnames]{xcolor}
\usepackage[colorlinks,citecolor=ForestGreen]{hyperref}
\usepackage{enumitem}
\usepackage{xcolor}
\usepackage{mathtools}

\usepackage{tikz}
\usepackage{subcaption}
\usetikzlibrary{decorations.pathmorphing, arrows.meta}
\tikzset{
  vertex/.style={circle, draw, fill=white, minimum size=4mm, inner sep=0pt, font=\small},
  cur/.style={circle, draw, fill=black!18, minimum size=4.5mm, inner sep=0pt, font=\small},
  epath/.style={thick, decorate,
                decoration={snake, amplitude=0.45mm, segment length=2.8mm,
                            pre length=2mm, post length=2mm}},
  cost/.style={fill=white, inner sep=1.5pt, font=\small}
}

\definecolor{DSgray}{cmyk}{0,0,0,0.7}

\usepackage{dsfont}

\newcommand{\Alg}{\ensuremath{\textsc{Alg}}\xspace}
\newcommand{\Opt}{\ensuremath{\textsc{Opt}}\xspace}

\newcommand{\E}{\mathbb{E}}
\newcommand{\F}{\mathcal{F}}
\newcommand{\pdir}{p_{\mathrm{dir}}}
\newcommand{\Gaf}{\Gamma_{\mathrm{after}}}

\newcommand{\RHAlg}{\textsc{RandHeavyTest}}

\DeclareMathOperator{\LHS}{LHS}
\DeclareMathOperator{\RHS}{RHS}

\newtheorem{lemma}{Lemma}
\newtheorem{proposition}[lemma]{Proposition}
\newtheorem{definition}[lemma]{Definition}

\newtheorem{theorem}[lemma]{Theorem}

\title{A tighter analysis of 
randomized cycle exploration}

\author{
}
\author{
Willy Arison Andriambolamanana\thanks{AIMS Rwanda. Email: \url{willy.andriambolamanana@aims.ac.rw}.}
\and Jan Hązła\thanks{AIMS Rwanda. Email: \url{jan.hazla@aims.ac.rw}.}
\and Sergio Tinaharimanjaka
\thanks{AIMS Rwanda. Email: \url{sergio.tinaharimanjaka@aims.ac.rw}.  
  The authors were supported by the Alexander von Humboldt Foundation German research chair funding.} 
}

\date{}

\begin{document}

\maketitle

\begin{abstract}
Recently, Baligács, Hązła and Volk gave the first randomized algorithm for online exploration of weighted cycles that strictly improves on the optimal deterministic competitive ratio of $(1+\sqrt3)/2 \approx 1.366$. For their algorithm $\RHAlg_{0.5}$, they proved an upper bound of $1 + (3-\sqrt{2})^2/8 \approx 1.3143$, leaving open whether their analysis is tight. We show that it is not: $\RHAlg_{0.5}$ is $1.3031$-competitive, and $(3-\sqrt3) \approx 1.2679$-competitive on cycles without a heavy edge (an edge heavier than the rest of the cycle together). We also give cycles with a heavy edge on which its ratio approaches $(27-2\sqrt{10})/16 \approx 1.2922$. Hence the competitive ratio of $\RHAlg_{0.5}$ lies between $1.2922$ and $1.3031$ and is approached only on cycles with a heavy edge. The proof is self-contained and uses a linear potential function.
\end{abstract}

\section{Introduction}

The online graph exploration problem is defined as follows. A single agent must explore an undirected, connected graph with non-negative edge weights. The agent starts at a vertex $s$. Initially, the rest of the graph is unknown: The agent only knows the edges incident to $s$, together with their weights and the vertices at their other ends. Whenever the agent visits a vertex for the first time, it learns all neighbours of the newly visited vertex and the weights of the edges to them. The agent may then traverse any known edge and pay its weight. The goal is to visit every vertex at least once and return to $s$ while minimizing the total cost, which is the total weight of all edge traversals.

The quality of an online exploration algorithm is measured by
its competitive ratio. Let $\Alg$ be a deterministic
algorithm, and denote by $\Alg(G, s)$ the cost incurred
by $\Alg$ on a graph $G$ and starting vertex $s$. Let
$\Opt(G)$ be the optimum offline cost of traversing $G$,
that is the minimum cost of a closed walk in $G$ visiting
all vertices at least once. We say that $\Alg$ is
$\rho$-competitive on a class of graphs $\mathcal{G}$ if $\Alg(G,s)\le \rho\Opt(G)$ for every $G\in\mathcal{G}$
and every $s\in V(G)$. If $\Alg$ is a randomized algorithm,
then $\Alg(G,s)$ is a random variable.
In that case, let us say that $\Alg$ is $\rho$-competitive
if $\E \Alg(G,s)\le\rho\Opt(G)$ for every $G\in\mathcal{G}$
and every $s\in V(G)$.

It has been a longstanding open problem whether there exists a constant-competitive algorithm for online graph exploration, see~\cite{BaligacsThesis} for a survey, and~\cite{BCZ26} for a recent claim of a positive resolution of this problem.
In this note, we focus on the special case
of online exploration of weighted cycles.
As we recount below, this case is simple enough
to establish a separation between randomized
and deterministic competitive ratios.
 However, 
the problem of finding the optimal randomized
competitive 
ratio seems more involved than it might first appear.

\begin{figure}[t]
  \centering
  \begin{tikzpicture}[scale=0.92]
    \def\R{2.3}
    \draw[epath] (90:\R) arc (90:195:\R);
    \draw[thick, red] (195:\R) arc (195:245:\R);
    \draw[dotted, thick] (245:\R) arc (245:310:\R);
    \draw[thick, red] (310:\R) arc (310:350:\R);
    \draw[epath] (-10:\R) arc (-10:90:\R);

    \draw[|-|, thick] (90:2.88) arc (90:-50:2.88);

    \draw[->, >=Stealth, thick, blue!70!black, dashed]
      (187:1.78) arc (187:-45:1.78);
    \node[font=\footnotesize, blue!70!black, align=center]
      at (75:0.82) {backtrack\\(cost $a+d$)};

    \draw[->, >=Stealth, thick, green!50!black]
      (203:1.78) arc (203:241:1.78);
    \node[font=\footnotesize, green!50!black, align=center]
      at (218:0.95) {direct\\(cost $b$)};

    \node[cur] (s) at (90:\R) {$s$};
    \node[cur] (v) at (195:\R) {$v$};
    \node[vertex] (P) at (245:\R) {};
    \node[vertex] (Q) at (310:\R) {};
    \node[cur] (back) at (-10:\R) {};

    \node[cost] at (142:2.75) {$a$};
    \node[cost] at (220:2.75) {$b$};
    \node[cost] at (20:2.88) {$d$};
    \node[font=\footnotesize, black!70] at (277:2.72) {unexplored};
  \end{tikzpicture}
  \caption{Exploration state $(a,b,d,C)$ on a cycle. Shaded vertices and wavy arcs have been visited ($s$ is the starting vertex and $v$ is the agent's current position); white vertices are not yet visited. Red edges are the two boundary edges, and the dotted arc represents the unknown remainder of the cycle. From $v$, the agent either makes a direct move across $b$ (green) or backtracks through $s$ at cost $a+d$ (dashed blue).}
  \label{fig:cycle-state}
\end{figure}
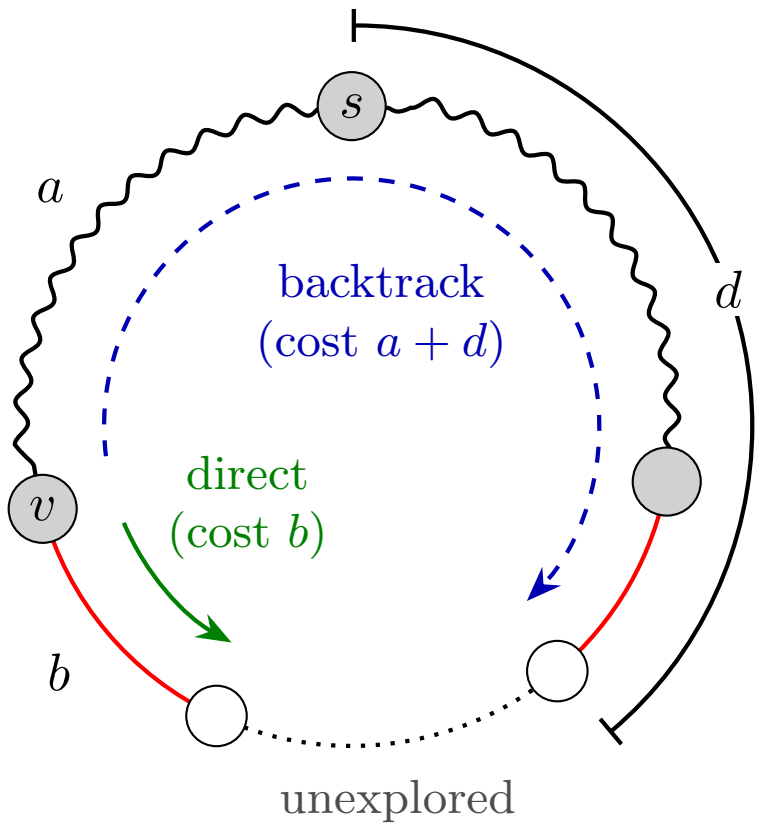

On a cycle, until the last vertex is visited, the explored part of the graph is always a path, and the agent is always at one of the two ends. 
Let us call an edge with one explored and one unexplored vertex a \emph{boundary edge}. Its weight is known to the agent but the edge itself has not been traversed yet. Accordingly, 
at every moment after the first step,
there are exactly two boundary edges, one at each end of the explored path: The \emph{direct boundary edge}, incident to the agent's current position, and the \emph{backtracking boundary edge}, at the other end. The state
of the exploration is described by $(a,b,d,C)$, where $a$ is the distance from the agent's current position to $s$ along the explored path, $b$ is the weight of the direct boundary edge, $d$ is the distance from $s$ to the unexplored endpoint of the backtracking boundary edge along the explored path, and $C$ is the total cost incurred by the agent so far. At each step before visiting the last vertex, the agent is facing a binary choice: Either go directly and incur cost $b$ or backtrack, incurring cost $a+d$ (see Figure~\ref{fig:cycle-state}).

Fix a cycle $\Lambda$ and let $\Opt$ denote the total cost of an optimal offline tour. 
An edge $e^*$ is called \emph{heavy} if its weight exceeds the total weight of all other edges. Such an edge is unique if it exists,
and in that case we also call the cycle heavy. We call a cycle \emph{light} if it has no heavy edge. The optimal tour has length $\Opt=2\sum_{e\ne e^*}w(e)$
if there is a heavy edge and $\Opt=\sum_{e}w(e)$ if the cycle is light.
During exploration, the agent might face a tradeoff
related to this dichotomy: If the direct boundary edge $b$
is heavier than the sum of all other discovered edges, then it might be the heavy edge,
in which case the optimum offline solution backtracks from it, or it might
not, in which case the offline solution goes directly over it.

Miyazaki, Morimoto and Okabe~\cite{miyazaki} proposed a deterministic algorithm
for online exploration of cycles with competitive ratio of $\frac{1+\sqrt{3}}{2}\approx 1.366$. They also showed that no deterministic algorithm
can have a strictly smaller ratio. The optimum algorithm can be taken to implement
the following rule: Go directly if and only if $b\le \sqrt{3}a+d$, see~\cite{baligacs2026randomization}. So far, so good: There is a simple algorithm
that achieves the best possible deterministic competitive ratio. Incidentally,
there are both light and heavy cycles for which this algorithm approaches the
ratio $\frac{1+\sqrt{3}}{2}$.

Recently, Baligács, Hązła and Volk~\cite{baligacs2026randomization}
proposed a family of randomized algorithms 
indexed by $\alpha>0$,
which they termed $\RHAlg_{\alpha}$.
The algorithm remains quite simple. The probability of the agent
going directly is given by $\pdir(a,b,d)=\frac{\alpha a}{b-d-a}$ or $\pdir(a,b,d)=1$,
if the value $\frac{\alpha a}{b-d-a}$ does not fall 
between 0 and 1. 
\cite{baligacs2026randomization} showed that the
competitive ratio of $\RHAlg_{0.5}$
is at most $(1 + r)$, where $r \coloneq \frac{(3 - \sqrt{2})^2}{8}\approx 0.3143$. 
The analysis bounds the cost incurred by the agent in
terms of a certain piecewise-linear potential function $\Phi(C,a,d)$.
The sequence of values of $\Phi(C,a,d)$ over time is a random process, which is analyzed
until the stopping time defined to be 
either the time of discovery of
the heavy edge (for heavy cycles), or of visiting the last vertex (for light cycles).
It is shown that $(\Phi_t)_t$ is a supermartingale, that is, at every step it holds 
$\E[\Phi_{t+1} \mid \F_t] \le \Phi_t$.

The supermartingale inequality is tight in the sense that there are states
$(a,b,d,C)$ where it holds $\E[\Phi_{t+1}\mid\F_t]=\Phi_t$.
Furthermore, the proof gives the same ratio $1+r$ for heavy and light cycles.
However, there is no matching lower bound, and it is left 
open if $\RHAlg_{0.5}$ is optimal, and if its analysis is tight.

In this note we suggest that the problem
of finding the optimal randomized competitive ratio might be more complicated than its deterministic counterpart.
We show that the analysis of $\RHAlg_{0.5}$ from~\cite{baligacs2026randomization}
is not tight. We obtain a slightly better bound around $1.3031$. 
Furthermore, our new analysis gives a strictly lower competitive ratio of $3-\sqrt{3}\approx 1.2679$ on light cycles. 
At the same time, we give a 
family of heavy cycles for which
the competitive ratio of $\RHAlg_{0.5}$ approaches 
a value around $1.2922$. 
Therefore, the heavy case must determine the overall competitive ratio for this algorithm. In other words, the bottleneck for the agent is not 
necessarily guessing if the cycle is light or heavy. Rather,
it seems to be guessing which of the sequence of progressively
heavier edges seen by the agent is the last one and therefore
the true heavy edge.

\begin{table}[!ht]
\centering
\begin{tabular}{|l|r|r|}
\hline
& Lower bound & Upper bound \\
\hline\hline
     Deterministic & $1.3660$ & $1.3660$ \\
     Randomized, any & $1.1155$ & $\mathbf{1.3031}$\\
     Forward-greedy & $1.2071$ & $\mathbf{1.3031}$\\
     $\RHAlg_{0.5}$ & $\mathbf{1.2922}$ & $\mathbf{1.3031}$\\
     $\RHAlg_{0.5}$, light cycles
     & - & $\mathbf{1.2679}$\\
     \hline
\end{tabular}
\caption{Known bounds on online cycle exploration
given by~\cite{miyazaki,baligacs2026randomization},
and this work (in bold).}
\label{tab:bounds}
\end{table}

The overall situation of randomized cycle exploration is therefore unclear,
as illustrated in Table~\ref{tab:bounds}. \cite{baligacs2026randomization}
gave a general lower bound around $1.1155$ and
a lower bound of $\frac{1+\sqrt{2}}{2}\approx 1.2071$ for a natural class of ``forward-greedy''
algorithms, which includes $\RHAlg_{\alpha}$ for every $\alpha>0$. However, they also observed that the
natural candidate $\frac{1+\sqrt{2}}{2}$ is not achieved
by any of the algorithms $\RHAlg_{\alpha}$. 

Several questions remain unanswered.
Is $1.2922$ the true competitive ratio of
$\RHAlg_{0.5}$? Which choice of $\alpha$
leads to the best competitive ratio of $\RHAlg_{\alpha}$?
Is the optimal randomized cycle exploration algorithm
forward-greedy? Finally, what is the true
competitive ratio of randomized online cycle exploration?

Experiments suggest that the choice of
$\alpha=0.5$ might not be special.
As discussed in Section~\ref{sec:main},
for all we know $\RHAlg_{\alpha}$
for $\alpha\approx 0.345$ might be
$1.2788$-competitive.
In this range of $\alpha$, the best lower
bounds we know of come from heavy cycles,
and we suspect that the light/heavy separation we show here holds more generally.
An LLM reported
that our proofs could be extended to
obtain a ratio around 1.2962 for
$\alpha\approx 0.42$.
Since it does not seem likely
that this improved bound is optimal, we
have not verified this claim and decided against pursuing this extension.

Our improved analysis 
comes from looking ``two steps ahead'': 
We define the stopping time to be when one of the two heaviest edges is discovered. At that moment, the other of the two edges remains invisible, which leads to a sharper bound on the cost incurred
in the rest of the algorithm. In particular,
we make use of a simple observation that the 
length $d$ of the path from $s$ to the backtracking
boundary edge can be bounded in terms of the
unexplored edges, see Lemma~\ref{cycle-invariant-lemma}. Furthermore, we replace a piecewise-linear potential from~\cite{baligacs2026randomization}
with a simpler linear potential. Despite
a more complicated proof than in~\cite{baligacs2026randomization}, arguably it is clearer how our choice of the potential
comes about.

\section{Our Results}
\label{sec:main}

We assume that the agent is positioned at the starting vertex $s$ at time
$t=0$. Then, it visits an 
unexplored vertex at every time step $t\ge 1$ until
all vertices are explored
at time $t=|V(\Lambda)|-1$. 
Recall the notation $(a,b,d,C)$ and the direct and backtracking boundary edges from the introduction. 
Given a fixed cycle, $a,b,d,C$ are random variables indexed by time.
The index will be omitted when clear from context.
Note that $b_t$ is well defined
for all $0<t<|V(\Lambda)|-1$,
and $a_t,d_t$ for $0<t< |V(\Lambda)|$.
Traversing the direct boundary edge is called a \emph{direct} move and moving along the explored path to traverse the backtracking boundary edge is called a \emph{backtracking} move.

Let us state the definition of the
algorithm $\RHAlg_{\alpha}$ introduced in~\cite{baligacs2026randomization}.
Our upper bound applies to this
algorithm for $\alpha=0.5$.

\begin{definition}[$\RHAlg_{\alpha}$]
\label{def:randheavytest}
At the first step the agent traverses the lighter of the two edges incident to $s$ (ties are broken arbitrarily). After that, in a state $(a,b,d)$ it moves directly with probability
\begin{equation}
\label{eq:pdir}
\pdir(a,b,d)=
\begin{cases}
1, & b\le d+(1+\alpha) a,\\[2pt]
\dfrac{\alpha a}{(b-d-a)}, & b>d+(1+\alpha) a.
\end{cases}
\end{equation}
Once all vertices have been explored, the agent returns to $s$ along a shortest path.
\end{definition}

Following~\cite{baligacs2026randomization}, we let
\begin{align}
r \coloneq \frac{(3-\sqrt2)^2}{8},
\qquad\text{in particular}\qquad
r\approx 0.3143\;.
\end{align}
Our main objective is showing that the competitive ratio of $\RHAlg_{0.5}$ is strictly less than $1+r$. In the analysis, we will use the easily checked equation
\begin{align}
2r+2\sqrt{r}-\frac{7}{4}=0\;.
\label{eq:14}
\end{align}
Let us define the constants that determine
the competitive ratio we obtain for heavy cycles:
\begin{definition}
\label{def:lambda0}
Let $\lambda_0,\sigma_0,\kappa_0$ be the unique 
positive solution
of the system of equations
\begin{align}
\label{eq:03}
\sigma_0&= \frac{16}{5}\lambda_0-\frac{3}{10}\;,\\
\kappa_0&= 4\lambda_0+2\sqrt{\lambda_0}-\frac{5}{4}
\label{eq:03a}\;,\\
3(1-\sigma_0)+\kappa_0&=4\sqrt{\sigma_0(\kappa_0-\sigma_0)}\;.
\label{eq:04}
\end{align}
\end{definition}

In Appendix~\ref{sec:lam-well-defined} we give
a short argument that those constants are well defined.
In any case, it is straightforward to check numerically that they satisfy $\lambda_0\approx 0.3031,\sigma_0\approx 0.6699$ and $\kappa_0\approx 1.0634$.
In the analysis, we will only use the relations
\eqref{eq:03}--\eqref{eq:04} as well
as easily checked facts $0\le\sigma_0\le 1\le\kappa_0$ and
$1/4\le \lambda_0<r$.
The equation~\eqref{eq:04} is motivated
by~\eqref{eq:13} in Lemma~\ref{lem:supermartingale},
and equations~\eqref{eq:03}
and~\eqref{eq:03a} by computations at
the end of the proof of Lemma~\ref{lemma:heavy-t2-lt-t1}.

\begin{theorem}
\label{thm:main}
For every cycle $\Lambda$, the algorithm $\RHAlg_{0.5}$ satisfies
\begin{align}
\mathbb{E}[\Alg] \le (1+\lambda_0)\Opt.
\end{align}
Furthermore, if $\Lambda$ is light, then it holds
\begin{align}
\mathbb{E}[\Alg] \le (1+\lambda_1)\Opt\;,
\end{align}
where $\lambda_1\coloneq 2-\sqrt{3}\approx 0.2679$.
\end{theorem}
We also give a simple lower bound valid for
every $\alpha>0$:
\begin{lemma}\label{lem:lower-bound}
For every $\alpha>0$
and every $\epsilon>0$, there
exists a weighted cycle $\Lambda$ 
for which the algorithm $\RHAlg_{\alpha}$
satisfies
\begin{align}
\E[\Alg]
&\ge (1+\lambda_{\mathrm{low}}(\alpha)-\epsilon)\Opt\;,
\end{align}
where $\lambda_{\mathrm{low}}(\alpha)\coloneq \frac{1}{4}\left(\sqrt{2+\alpha}-\sqrt{\alpha(1-\alpha)}\right)^2$ for
$\alpha<\sqrt{3}-1$ and
$\lambda_\mathrm{low}(\alpha)\coloneq\alpha/2$
for $\alpha\ge\sqrt{3}-1$.
\end{lemma}

In particular, 
it holds $\lambda_{\mathrm{low}}(1/2)=\frac{11-2\sqrt{10}}{16}\approx 0.2922$.
Since this is strictly more than $\lambda_1$,
the true competitive ratio of $\RHAlg_{0.5}$
is approached only by heavy cycles.

Furthermore, it can be checked that
$\min_{\alpha}\lambda_{\mathrm{low}}(\alpha)\ge 0.2787$ and that the minimum is achieved around
$\alpha\approx 0.345$. Hence, this
example confirms the statement from~\cite{baligacs2026randomization} that
no algorithm in the $\RHAlg_{\alpha}$
family approaches the natural lower bound
for the competitive ratio of
$\frac{1+\sqrt{2}}{2}\approx 1.2071$.

\paragraph{Note on AI use.}
The idea of improving the analysis of $\RHAlg_{0.5}$ 
by analyzing the two heaviest edges was conceived
by the authors, taking~\cite{baligacs2026randomization}
as the starting point. The initial version of the  proof was produced without the use of AI.
Subsequently, the proof was simplified and improved with LLM assistance. The lower bound was
suggested by an LLM.

\section{Preliminaries}
From here until the end of Section~\ref{sec:light}
we fix $\alpha=0.5$.
Let $\Lambda$ be a fixed weighted cycle.
For $0\le t< |V(\Lambda)|$, let $\mathcal{F}_t$ denote the filtration
induced by the history of
$\RHAlg_{0.5}$ up to time $t$.
Let us state a useful bound on $d$
in terms of a weight of an edge which has
not yet been traversed:

\begin{lemma}[Cycle invariant]
\label{cycle-invariant-lemma}
Let $0<t<|V(\Lambda)|$. Suppose that there is a number $k$ such that every edge on the path from the agent's position at time $t$ to $s$, and every edge on the path from $s$ to the unexplored endpoint of the backtracking boundary edge at time $t$, has weight at most $k$. 
(In other words, every edge in the $a$-path and
every edge in the $d$-path has weight at most $k$.)
Then,
\begin{align}
k\ge \frac35 d_t.
\end{align}
\end{lemma}
\begin{proof}
We argue by induction on $t$. At $t=1$, the backtracking boundary edge is incident to $s$, so $d_1$ is the weight of that single edge and by assumption $d_1\le k$. Hence $k\ge d_1\ge \frac35d_1$.

If the assumption holds at some time $t>1$, it must have also
held at time $t-1$, with the same value of $k$. By induction,
$k\ge \frac{3}{5}d_{t-1}$.
If the agent moved directly at time $t-1$, then $d_{t}=d_{t-1}$, and the claim follows. 

If the agent backtracked, the assumption
implies $b_{t-1}\le k$. Since the agent backtracked,
it must be $(\pdir)_{t-1}<1$, in particular
$b_{t-1}>\frac32a_{t-1}+d_{t-1}\ge \frac32a_{t-1}$. Hence, $d_{t}=a_{t-1}+b_{t-1}<\frac{5}{3}b_{t-1}\le\frac{5}{3} k$.
\end{proof}

\begin{lemma}\label{pdir-bound}
    Let $p\coloneq\pdir(a,b,d)$. Then, it holds $p(b - a - d) \le a/2$.
\end{lemma}
\begin{proof}
    For $p=1$, $b \le \frac{3}{2}a + d \iff b - a - d \le a/2$. For $p < 1$, we have $p(b-a-d) = a/2.$
\end{proof}

We will make use of a family
of linear potential functions:

\begin{lemma}
\label{lem:supermartingale}
For $\sigma\ge 0,\kappa\ge 1$, consider the potential
\begin{align}
\Phi=\Phi(C,a,d)&\coloneq
C-\kappa a-\sigma d\;.
\end{align}
If $\sigma$ and $\kappa$ satisfy
\begin{align}
    \sigma&\le \kappa\;,
    &3(1-\sigma)+\kappa\le
    4\sqrt{\sigma(\kappa-\sigma)}\;,
    \label{eq:13}
\end{align}
then the random process $\Phi_t$
satisfies $\Phi_1\le 0$ and
$\E[\Phi_{t+1}\;\vert\;\mathcal{F}_t]\le
\Phi_t$ at all times $0< t<|V(\Lambda)|-1$.
In particular, it holds
\begin{align}
\label{eq:martingale-expectation}
\E[\Phi_T]\le 0
\end{align}
for any stopping time $T$ such that
$0< T< |V(\Lambda)|$.
\end{lemma}

\begin{proof}
At time $t=1$ we have $C=a$, so
$\Phi_1=-(\kappa-1)a-\sigma d\le 0$.
Condition on some execution of the algorithm
until time $t<|V|-1$ and let $a,b,d$
be the respective values at that time.
Let $p\coloneq \pdir(a,b,d)$.

If the agent goes directly then 
$a_{t+1}=a_t+b_t$, $C_{t+1}=C_t+b_t$,
$d_{t+1}=d_t$ and
the potential
change is $\Phi_{t+1}-\Phi_t=-(\kappa-1)b_t\le 0$. In particular, $\Phi_{t+1}\le \Phi_t$
if $p=1$.
If the agent backtracks, then
$C_{t+1}=C_t+a_t+d_t$, $a_{t+1}=d_t$,
$d_{t+1}=a_t+b_t$ and
$\Phi_{t+1}-\Phi_t=a_t+d_t-\kappa(d_t-a_t)
-\sigma(a_t+b_t-d_t)=(1+\kappa-\sigma)a_t
+(1-\kappa+\sigma)d_t-\sigma b_t$.
Hence, if $p<1$ then
let $x\coloneq b-a-d$ and we see that
\begin{align}
\E[\Phi_{t+1}-\Phi_t\;\vert\;\mathcal{F}_t]
&=\frac{a}{2x}(1-\kappa)(a+d+x)+\left(1-\frac{a}{2x}\right)\left(
(1+\kappa-2\sigma)a+(1-\kappa)d
-\sigma x
\right)\\
&=\frac{3(1-\sigma)+\kappa}{2}a
+(1-\kappa)d
-\sigma x-(\kappa-\sigma)\frac{a^2}{x}\\
&\le
\frac{3(1-\sigma)+\kappa}{2}a
-(\kappa-1)d-2\sqrt{\sigma(\kappa-\sigma)}a
\le 0\;,
\end{align}
where in the last line we used the
arithmetic--geometric mean (AM--GM) inequality and~\eqref{eq:13}.

The ``in particular'' statement is a straightforward application of the optional stopping theorem.
\end{proof}

In the two following sections we will  prove upper bounds
on the competitive ratio of
the algorithm $\RHAlg_{0.5}$, separately
for heavy and for light cycles.
In both sections, we will use the following
stopping time construction
and the accompanying notation.
Let $\Lambda$ be a weighted cycle and let 
$b'$ denote its maximum edge weight. 
Let us fix a choice of an edge with weight $b'$
and refer to it as the maximum edge.
(If the cycle is heavy, we will also refer to it 
as the heavy edge.)
At the same time,
let $b''$ be the maximum weight among all edges
excluding the maximum edge.
Similarly, we fix a choice of an edge (different from 
the maximum edge) with weight $b''$
and refer to it from now on as the second
heaviest edge.

Let $T_1$ be the first time at which an endpoint of the maximum edge is visited, and let $T_2$ be
the first time at which an endpoint of the second heaviest edge is visited. We will work
with the stopping time $T:=\min(T_1,T_2)$.
Note that depending on the cycle $\Lambda$, one of the three possibilities holds deterministically:
Either $T=T_1=0$ (if the maximum edge is touching the starting vertex $s$),
or $T_1>T_2=T=0$ (if the second heaviest edge is touching $s$, but the maximum edge is not),
or $T>0$ (if neither of the two heaviest edges is touching $s$). In the last case, it holds $T_1\ne T_2$,
since after the first step only one new edge
(the direct boundary edge) is discovered at every time.
Figure~\ref{fig:cycle-decompositions} illustrates the two cycle decompositions
that arise at the stopping time in those cases.
We use $\Gaf$ to denote the cost incurred after the stopping time $T$. 
 
In several places, we will use the
property of $\RHAlg_{\alpha}$ which is termed
\emph{forward-greediness} in~\cite{baligacs2026randomization}:
If $b\le a+d$, then the agent goes
directly with probability 1.
In particular, the agent will never
backtrack at a time strictly after
discovering the maximum edge,
i.e., for $t>T_1$.
Similarly, after discovering the second
heaviest edge, the agent might backtrack
at most once more when it discovers the maximum edge.
We will also use the following fact that is
an application of Lemma~\ref{cycle-invariant-lemma}:
If $T>0$, then at time $T$ the second heaviest edge
is at least as heavy as any of the edges in the $a$-path
and $d$-path, hence it holds $b''\ge \frac{3}{5}d$.

\section{The Heavy Case}

\begin{proposition}\label{prop1}
For every cycle $\Lambda$ with a heavy edge, 
for the algorithm $\RHAlg_{0.5}$, it holds
\(\E[\Alg] \le (1+\lambda_0 )\Opt\).
\end{proposition}

This section contains a proof of Proposition~\ref{prop1}.
We will use the potential $\Phi(C,a,d)=C-\kappa a-\sigma d$
with values
$\kappa=\kappa_0$ and $\sigma=\sigma_0$,
where
$\lambda_0,\sigma_0,\kappa_0$ is the triple
from Definition~\ref{def:lambda0}.
Accordingly, in the rest of this section, we will write
$\sigma=\sigma_0$ and $\kappa=\kappa_0$
for readability.
Note that due to \eqref{eq:04} and
$\sigma\le 1\le \kappa$, indeed our choice of
$\sigma$ and $\kappa$
satisfies the assumptions of Lemma~\ref{lem:supermartingale}.

\begin{figure}[t]
  \centering
  \begin{subfigure}[t]{0.48\textwidth}
    \centering
    \begin{tikzpicture}[scale=0.72]
      \def\R{2.1}
      \draw[epath] (90:\R) arc (90:195:\R);
      \draw[thick, red] (195:\R) arc (195:240:\R);
      \draw[dotted, thick] (240:\R) arc (240:310:\R);
      \draw[thick, red] (310:\R) arc (310:350:\R);
      \draw[epath] (-10:\R) arc (-10:90:\R);
      \draw[|-|, thick] (90:2.70) arc (90:-50:2.70);
      \node[cur] (s) at (90:\R) {$s$};
      \node[cur] (v) at (195:\R) {$v$};
      \node[vertex] (P) at (240:\R) {};
      \node[vertex] (Q) at (310:\R) {};
      \node[cur] (back) at (-10:\R) {};
      \node[cost] at (142:2.62) {$a$};
      \node[cost] at (218:2.58) {$b$};
      \node[cost] at (275:2.55) {$\ell$};
      \node[cost] at (20:2.70) {$d$};
    \end{tikzpicture}
    \caption{$T_1<T_2$: $(a,b,\ell,d)$ with $b=b'$.}
    \label{fig:decomp-t1}
  \end{subfigure}
  \hfill
  \begin{subfigure}[t]{0.48\textwidth}
    \centering
    \begin{tikzpicture}[scale=0.72]
      \def\R{2.1}
      \draw[epath] (90:\R) arc (90:168:\R);
      \draw[thick, red] (168:\R) arc (168:204:\R);
      \draw[dotted, thick] (204:\R) arc (204:250:\R);
      \draw[very thick, violet, densely dashed] (250:\R) arc (250:290:\R);
      \draw[dotted, thick] (290:\R) arc (290:334:\R);
      \draw[thick, red] (334:\R) arc (334:368:\R);
      \draw[epath] (8:\R) arc (8:90:\R);
      \draw[|-|, thick] (90:2.70) arc (90:-26:2.70);
      \node[cur] (s) at (90:\R) {$s$};
      \node[cur] (v) at (168:\R) {$v$};
      \node[vertex] (P) at (204:\R) {};
      \node[vertex] (U1) at (250:\R) {};
      \node[vertex] (U2) at (290:\R) {};
      \node[vertex] (Q) at (334:\R) {};
      \node[cur] (back) at (8:\R) {};
      \node[cost] at (129:2.60) {$a$};
      \node[cost] at (186:2.55) {$b$};
      \node[cost] at (227:2.55) {$f$};
      \node[cost] at (270:2.58) {$b'$};
      \node[cost] at (312:2.55) {$\ell$};
      \node[cost] at (32:2.70) {$d$};
    \end{tikzpicture}
    \caption{$T_2<T_1$: $(a,b,f,b',\ell,d)$ with $b=b''$.}
    \label{fig:decomp-t2}
  \end{subfigure}
  \caption{Cycle decompositions at the stopping time. Shaded vertices and wavy arcs have been visited. Red edges are the two boundary edges. Dotted arcs represent
  the unexplored part of the cycle. The only new element is the dashed violet edge in~\ref{fig:decomp-t2}, which represents the still-invisible heaviest edge~$b'$.}
  \label{fig:cycle-decompositions}
\end{figure}
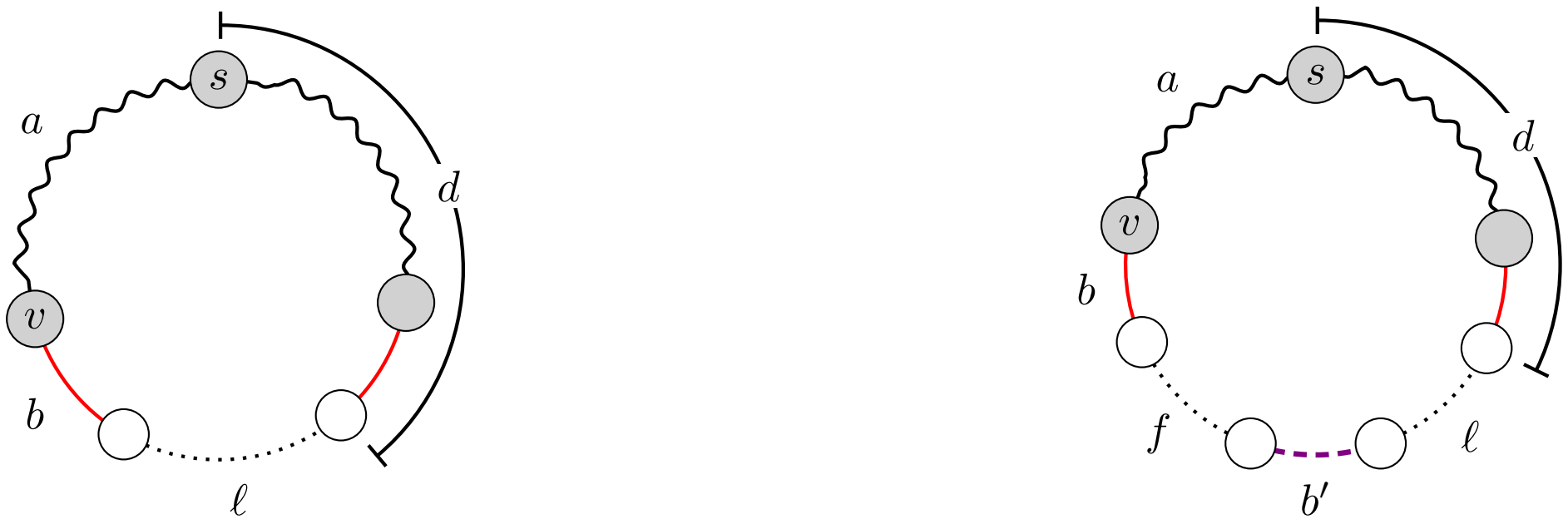

\begin{lemma}\label{lemma:t1-zero}
If a heavy cycle $\Lambda$ is such that $T_1=0$, then
\begin{align}
\Alg=\Opt\;.
\end{align}
\end{lemma}

\begin{proof}
This is trivial, since in this case the algorithm will not choose the heavy edge in the first step.
Then, it will go directly until visiting the other endpoint of the heavy edge, at which point  all vertices are visited and the algorithm optimally goes back avoiding $b'$.
\end{proof}

\begin{lemma}\label{lemma:t2-zero}
If a heavy cycle $\Lambda$ is such that $T_2=0<T_1$, then
\begin{align}
\E[\Alg]\le\frac54\Opt.
\end{align}
\end{lemma}

\begin{proof}
If $T_2=0$, but $T_1>0$, the agent
will move directly until it encounters the
heavy edge $b'$. At that time, the cycle decomposes from $s$ into paths of lengths $a,b,\ell,d$ (see Figure~\ref{fig:decomp-t1}),
where $b=b'$ and $\ell$ is the part of the cycle which
is not yet discovered.
The only possible randomization occurs at this
step with
$p:=\pdir(a,b,d)$.
Therefore, substituting $\Opt=2(a+\ell+d)$,
\begin{align}
\E[\Alg] & = a + p(b + \ell + d) + (1-p)(a + 2d + 2\ell)\\
&=\Opt+p(b-a-\ell-d) \overset{\text{Lem \ref{pdir-bound}}}{\le} \Opt + \frac{a}{2}\le \frac{5}{4}\Opt\;.\qedhere
\end{align}
\end{proof}

\begin{lemma}\label{lemma:heavy-t1-lt-t2}
Let $\Lambda$ be a cycle with
a heavy edge such that $T>0$.
If $T=T_1<T_2$, then it holds
\begin{align}
\E[\Alg\;\vert\;\F_T]
&\le (1+\lambda_0)\Opt + \Phi_T\;.
\end{align}
\end{lemma}

\begin{proof}
Condition on the situation at time
$T$ such that $0<T=T_1<T_2$,
that is the heavy edge is discovered
before the second heaviest edge.
Let us decompose the cycle starting from $s$ into paths of lengths $a,b,\ell,d$ (see Figure~\ref{fig:decomp-t1}),
where $b=b'$.
Here the second heaviest edge $b''$ lies in the invisible remainder whose total weight is $\ell$, so Lemma~\ref{cycle-invariant-lemma} gives
\begin{align} \label{heavy-t1-le-t2-inv}
\ell\ge b''\ge \frac{3}{5}d \;.
\end{align}
Let $p\coloneq\pdir(a,b,d)$.
Since $b$ is the heavy edge, the agent
will not backtrack at any time after $T$.
Recall that $\Gaf$ denotes the cost incurred after $T$.
Using Lemma~\ref{pdir-bound},
\begin{align}
\E[\Gaf\;\vert\;\F_T]&=p(b+\ell+d)
+(1-p)(a + 2\ell + 2d)\\
&=a+2d+2\ell+p(b-a-d-\ell)
\le \frac{3}{2}a+2d+2\ell\;.
\end{align}
Therefore,
\begin{align}
\E[\Alg\;\vert\;\F_T]
&=C+\E[\Gaf\;\vert\;\F_T]
=\kappa a+\sigma d+\Phi_T+\E[\Gaf\;\vert\;\F_T]\\
&\le
\left(\frac{3}{2}+\kappa\right)a
+\left(2+\sigma\right)d+2\ell+\Phi_T\;,
\end{align}
hence, using $\Opt=2(a+d+\ell)$
and $\lambda_0\le r$,
\begin{align}
&(1+\lambda_0)\Opt+\Phi_T-\E[\Alg\;\vert\;\F_T]
\\
&\qquad \ge
\left(2\lambda_0+\frac{1}{2}-\kappa\right)a
+\left(2\lambda_0-\sigma\right)d
+2\lambda_0 \ell
\overset{\text{\eqref{heavy-t1-le-t2-inv}}}{\ge}
\left(2\lambda_0+\frac{1}{2}-\kappa\right)a
+\left(
\frac{16}{5}\lambda_0-\sigma\right)d
\\
&\qquad
\overset{\text{\eqref{eq:03}\eqref{eq:03a}}}{=}
\left(-2\lambda_0-2\sqrt{\lambda_0}+\frac{7}{4}\right)a
+\frac{3}{10}d
\ge
\left(-2r-2\sqrt{r}+\frac{7}{4}\right)a
\overset{\text{\eqref{eq:14}}}{=} 0\;.
\qedhere\end{align}
\end{proof}

\begin{lemma}
\label{lemma:heavy-t2-lt-t1}
Let $\Lambda$ be a heavy cycle such that $T>0$. If $T=T_2<T_1$, then it holds
\begin{align}
\E[\Alg\;\vert\;\F_T]
&\le (1+\lambda_0)\Opt + \Phi_T\;.
\end{align}
\end{lemma}

\begin{proof}
Condition on the situation at time
$T$ such that $0<T=T_2<T_1$.
The agent is at an endpoint of the second heaviest edge, which is therefore the direct boundary edge. Let us decompose the cycle $\Lambda$ starting from $s$ into paths of lengths $a,b,f,b',\ell,d$ (see Figure~\ref{fig:decomp-t2}),
where $f$ and $\ell$ are the two parts of the invisible remainder separated by the heavy edge $b'$.
Heaviness means $b' > a+b+f+\ell+d$, hence $\Opt = 2(a+b+f+\ell+d)$.

 Note that after
$T$ no backtracking
can occur except when $b'$ is encountered.
Accordingly, let $p_1 \coloneq \pdir(a,b,d)$, $p_2 \coloneq \pdir(a+b+f,b',d)$, and
$p_3 \coloneq \pdir(d+\ell,b',a+b)$.
Then,
\begin{align}
&\E[\Gaf\;\vert\;\mathcal{F}_T] 
= 
p_1 \Big( b + f + p_2(b' + \ell + d) + (1 - p_2)(f + b + a + 2d + 2\ell) \Big) \\
&\qquad+ (1 - p_1) \Big( a + d + \ell + p_3(b' + f + b + a) + (1 - p_3)(\ell + d + 2a + 2b + 2f) \Big)\\
&\qquad \eqqcolon p_1 A + (1 - p_1) B.
\end{align}
By Lemma~\ref{pdir-bound},
\begin{align}
    p_2(b' - a - b - d - f) &\le \frac{a + b + f}{2}\;,
    & p_3(b' - d - \ell - a - b) &\le \frac{d + \ell}{2}\;.
    \label{ieq-p2}
\end{align}
Hence,
\begin{align}
    A &= b + f + p_2(b' + \ell + d) + (1 - p_2)(f + b + a + 2d + 2\ell)
    \\
    &=a+2b+2d+p_2(b'-a-b-d-f)+2f+(2-p_2) \ell\\
   &\overset{\eqref{ieq-p2}}{\le} a + 2b  + 2d + \frac{a + b + f}{2}
   +2f+(2-p_2) \ell\\
  &= \frac{3}{2}a + \frac{5}{2}b + 2d +
  \frac{5}{2}f+\ell(2-p_2)
  \eqqcolon A_0 + \frac{5}{2}f + \ell(2-p_2)
\end{align}
and
\begin{align}
    B &= a + d + \ell + p_3(b' + f + b + a) + (1 - p_3)(\ell + d + 2a + 2b + 2f) \\
  &= 3a + 2b + 2d + p_3(b' - d-\ell-a - b) + (2-p_3)f + 2\ell \\
  & 
  \overset{\eqref{ieq-p2}}{\le} 3a + 2b + 2d  + \frac{d + \ell}{2} +(2- p_3) f+2 \ell \\
  &= 3a + 2b + \frac{5}{2}d +(2-p_3)f+\frac{5}{2}\ell
  \eqqcolon B_0 + (2-p_3)f + \frac{5}{2}\ell\;.
\end{align}
Since $p_1,p_2$ and $p_3$ are probabilities, it follows
\begin{align}
\E[\Gaf\;\vert\;\F_T] &\le p_1 \left(A_0 + \frac{5}{2}f + (2-p_2)\ell\right) + (1-p_1)\left(B_0 + (2-p_3)f+ \frac{5}{2}\ell\right)\\
  &= p_1 A_0 + (1-p_1) B_0 + f\left(p_1\frac{5}{2} +(1-p_1)(2-p_3)\right)
     + \ell\left(p_1(2-p_2) + (1-p_1)\frac{5}{2} \right)\\
  &\le p_1 A_0 + (1-p_1) B_0 + \frac{5}{2}(f + \ell),
\end{align}
and therefore
\begin{align}
\E[\Alg\mid\F_T] &= C + \E[\Gaf\;\vert\;\F_T]
\le \kappa a+\sigma d+\Phi_T 
+ p_1 A_0 + (1-p_1) B_0 + \frac{5}{2}(f + \ell)\\
&=(3+\kappa)a+2b+\left(\frac{5}{2}+\sigma\right)d
-p_1\left(\frac{3}{2}a-\frac{1}{2}b+\frac{1}{2}d\right)
+\frac{5}{2}(f+\ell)+\Phi_T\;.
\end{align}
Note that it suffices to prove
\begin{align}
\LHS&\coloneq 
(3+\kappa)a+2b+\left(\frac{5}{2}+\sigma\right)d
-p_1\left(\frac{3}{2}a-\frac{1}{2}b+\frac{1}{2}d\right)
\le(1+\lambda_0)\cdot 2(a+b+d)\;,
\label{eq:potential-to-show}
\end{align}
since $2(1+\lambda_0)\ge \frac{5}{2}$ and then it follows
\begin{align}
\E[\Alg\mid\F_T]
\le 2(1+\lambda_0)(a+b+d)+\frac52(f+\ell)+\Phi_T
\le (1+\lambda_0)\Opt+\Phi_T\;.
\end{align}
Therefore, from now on we focus on showing~\eqref{eq:potential-to-show},
splitting the proof into two cases.
\paragraph{Case $p_1<1$ ($b>\tfrac32a+d$).}
Let $x\coloneq b-a-d>\tfrac a2$, so that $b=a+d+x$ and $p_1=\frac{a}{2x}$.
Applying the AM--GM inequality
$2\lambda_0 x+\frac{a^2}{2x}\ge2\sqrt{\lambda_0}a$,
\begin{align}
&2(1+\lambda_0)(2a+2d+x)-\LHS\\
&\qquad=
2(1+\lambda_0)(2a+2d+x)
-\left(3+\kappa\right)a
-2(a+d+x)-\left(\frac{5}{2}+\sigma\right)d
+\frac{a}{2x}\left(\frac{2a-x}{2}\right)
\\&\qquad=
\left(4\lambda_0-\frac{5}{4}-\kappa\right)a
+\left(4\lambda_0-\frac{1}{2}-\sigma\right)d
+2\lambda_0 x+\frac{a^2}{2x}
\\&\qquad\ge
\left(4\lambda_0+2\sqrt{\lambda_0}-\frac{5}{4}-\kappa\right)a
+\left(4\lambda_0-\frac{1}{2}-\sigma\right)d
\overset{\text{\eqref{eq:03}\eqref{eq:03a}}}{=}
\left(\frac{4\lambda_0-1}{5}\right)d
\ge 0\;,
\end{align}
where in the last step we used $\lambda_0\ge\frac{1}{4}$.
\paragraph{Case $p_1=1$ ($b\le\tfrac32a+d$).}
Again, we calculate,
using $b\ge \frac{3}{5}d$ which follows
from Lemma~\ref{cycle-invariant-lemma},
as well as $\lambda_0\ge \frac{1}{4}$,
\begin{align}
&2(1+\lambda_0)(a+b+d)-\LHS\\
&\qquad=
2(1+\lambda_0)(a+b+d)-
\left(3+\kappa\right)a-2b
-\left(\frac{5}{2}+\sigma\right)d
+\frac{3}{2}a-\frac{1}{2}b+\frac{1}{2}d
\\
&\qquad=
\left(2\lambda_0+\frac{1}{2}-\kappa\right)a+\left(2\lambda_0-\frac{1}{2}\right)b
+\left(2\lambda_0-\sigma\right)d\\
&\qquad\ge
\left(2\lambda_0+\frac{1}{2}-\kappa\right)a
+\left(\frac{16}{5}\lambda_0-\frac{3}{10}-\sigma\right)d
\overset{\text{\eqref{eq:03}\eqref{eq:03a}}}{=}
\left(-2\lambda_0-2\sqrt{\lambda_0}+\frac{7}{4}\right)a
\label{eq:08}\\
&\qquad\ge 
\left(-2r-2\sqrt{r}+\frac{7}{4}\right)a
= 0\;,
\label{eq:09}
\end{align}
where in the last line we used
$\lambda_0\le r$.
\end{proof}

\subsection*{Proof of Proposition~\ref{prop1}}

If a cycle $\Lambda$ is such that $T=0$,
then $\E[\Alg]\le 5/4\cdot \Opt\le(1+\lambda_0)\Opt$
by Lemmas~\ref{lemma:t1-zero} and~\ref{lemma:t2-zero}.
If $\Lambda$ is such that $T>0$, then
by Lemmas~\ref{lemma:heavy-t1-lt-t2}, \ref{lemma:heavy-t2-lt-t1},
and equation~\eqref{eq:martingale-expectation} it follows
\begin{align}
\E\Alg
&=\E\Big[\E[\Alg\;\vert\;\F_T]\Big]
\le (1+\lambda_0)\Opt+\E\Phi_T
\le(1+\lambda_0)\Opt\;.
\end{align}

\section{The Light Case} \label{sec:light}

\begin{proposition}\label{prop2}
For every light cycle $\Lambda$, for the algorithm $\RHAlg_{0.5}$, it holds
\(\E[\Alg] \le (1 +\lambda_1) \Opt\),
where $\lambda_1=2-\sqrt{3}\approx 0.2679$.
\end{proposition}

The overall strategy to prove Proposition~\ref{prop2}
is similar to the heavy case.
Here, we will use the potential
$\Phi(C,a,d)=C-\kappa a-\sigma d$
for some $\sigma\ge 0$,
$\kappa\ge 1$ which satisfy
the conditions in~\eqref{eq:13} and,
additionally,
\begin{align}
2\lambda_1\le \sigma&\le \frac{11}{5}\lambda_1\;,
&\kappa\le \min\left(1+\lambda_1, 2c+2\sqrt{c}-1\right)\;,
\label{eq:15}
\end{align}
where $c\coloneq \frac{16\lambda_1-5\sigma}{3}$.
Such a choice is not unique and it can be mechanically checked that $\sigma=\frac{7}{12}\approx 0.5833$ and
$\kappa=\frac{63}{50}=1.26$ is a valid choice.
The bottleneck is not the choice of $\sigma$
and $\kappa$, but rather the following estimate:

\begin{lemma}\label{bound-dir}
For any $a,b,d\ge 0$ and $p\coloneq \pdir(a,b,d)$,
and for $0\le\mu\le 2a$,
it holds
\begin{align}
    (1-p)\mu
    \le \lambda_1\max\left(\mu+2(b-d-a), 0\right)\;.
\end{align}
\end{lemma}
\begin{proof}
If $p=1$,
there is nothing to prove. If $p<1$,
then $a<2(b-a-d)$, in particular
$x\coloneq b-a-d> 0$. By $\mu\le 2a$
it follows $1-\frac{a}{2x}\le 1-\frac{\mu}{4x}$,
and it is sufficient to
prove
\begin{align}
\left(1-\frac{\mu}{4x}\right)\mu\le (2-\sqrt{3})(\mu+2x)
\end{align}
for all $\mu\ge 0, x>0$. But indeed,
\begin{align}
(2-\sqrt{3})(\mu+2x)-\left(1-\frac{\mu}{4x}\right)\mu
&=\frac{\left(\mu-2(\sqrt{3}-1)x\right)^2}{4x}\ge 0\;.
\qedhere
\end{align}
\end{proof}

\begin{lemma}\label{lem:light-border}
If $\Lambda$ has no heavy edge and $T=0$, then $\E[\Alg]\le(1+\lambda_1)\Opt$.
\end{lemma}
\begin{proof}

The first case is $T_1=0$, that is
the maximum edge is incident to $s$. 
In that case, the agent always goes directly and
$\Alg=\Opt$.

The second possibility is $T_1>T_2=0$, that
is the maximum edge $b'$ is not incident to $s$, but the second heaviest edge $b''$ is. 
In that case the agent will go directly
until the maximum edge is encountered,
where the only possible backtracking
can occur. 
Decompose the cycle at that time starting from $s$ into paths of lengths $a,b,\ell,d$ (see Figure~\ref{fig:decomp-t1}).
Let $p\coloneq\pdir(a,b,d)$. 
If the agent moves directly, it continues directly and pays $b+\ell+d$. If it backtracks, it
pays $a$ to go back to the start,
and then reaches $b$ from the other side
and returns over the shorter of the two available paths
for a total cost of at most $a+\Opt$. Hence
\begin{align}
\E[\Alg]
&\le a+ p(b+\ell+d)+(1-p)(a+\Opt)
=\Opt+2a(1-p)\\
&\overset{\text{Lem \ref{bound-dir}}}{\le}
\Opt + \lambda_1\max(2(b-d),0)
\le \Opt+\lambda_1 2b
\le (1+\lambda_1)\Opt\;,
\end{align}
where in the last step we use the fact
that $b$ is not heavy, therefore
$2b\le \Opt$.
\end{proof}

\begin{lemma}\label{lem:light-normal}
Suppose $\Lambda$ is light and such that $T>0$. Then,
\begin{align}
\E[\Alg\;\vert\;\F_T]&\le (1+\lambda_1)\Opt+\Phi_T\;.
\end{align}
\end{lemma}

\begin{proof}

We will bound the expected remaining cost
$\E[\Gaf\;\vert\;\F_T]$
by considering two cases: $T_1<T_2$
and $T_2<T_1$. Then, we will continue
with one calculation that covers both cases.

\paragraph{Case 1: $T_1<T_2$.}

Consider the situation at time $T=T_1<T_2$:
An
endpoint of the maximum edge is visited before any endpoint of the second
heaviest edge.
Decompose the
cycle as a cyclic order starting from $s$ into paths of lengths $a,b,\ell,d$ (see Figure~\ref{fig:decomp-t1}),
where $b=b'$. Let $p\coloneq\pdir(a,b,d)$.
In that case, we make the following estimate:
\begin{lemma}
\label{lem:light-t1-less-t2}
$\E[\Gaf\;\vert\;\F_T]
\le d+\ell+pb+(1-p)(a+\min\{a+b,d+\ell\})$.
\end{lemma}

\begin{proof}
If the agent moves directly, it pays $b$, then traverses the whole
invisible remainder of weight $\ell$ and reaches the unexplored endpoint of
the backtracking boundary edge, where every vertex has been visited; the
return to $s$ costs either $d$ or $a + b + \ell$, that is $\min(d, a + b + \ell) \le d$.
If the agent backtracks, it pays
$a+d+\ell$ to reach the maximum edge from the other
side and then $\min\{a+b,d+\ell\}$ to come back to
$s$. Consequently,
\begin{align}
\E[\Gaf\mid\F_T]
&\le p(b+\ell+d)+(1-p)\bigl(a+d+\ell+\min\{a+b,d+\ell\}\bigr)\\
&=d+\ell+pb+(1-p)\bigl(a+\min\{a+b,d+\ell\}\big)\;.\qedhere
\end{align}
\end{proof}

\paragraph{Case 2: $T_2<T_1$.}

Condition on the situation at time $T$ such that $T=T_2<T_1$: an
endpoint of the second heaviest edge is visited before any endpoint of the maximum edge. Hence, the direct boundary edge is the second heaviest
and satisfies $b=b''$, and the maximum edge lies in the
invisible remainder.
Decompose the cycle starting from $s$ into paths of lengths $a,b,f,b',\ell,d$ (see Figure~\ref{fig:decomp-t2}),
and let $L\coloneq f+b'+\ell$ be the length
of the invisible remainder, and furthermore
let $H\coloneq\min\{L,a+b+d\}$. 
Let $p\coloneq\pdir(a,b,d)$.
In that case:
\begin{lemma}
\label{lem:light-t2-less-t1}
$\E[\Gaf\;\vert\;\F_T]
\le d+H+pb+(1-p)\big(a+\min\{a+b,d+H\}\big)+(1+\lambda_1)(L-H)$.
\end{lemma}

\begin{proof}
Let 
$p_2\coloneq\pdir(a+b+f,b',d)$ and
$p_3\coloneq\pdir(d+\ell,b',a+b)$, and put
\begin{align}
\mu_2\coloneq\min\{\Opt-2b',\,2(a+b+f)\} , \qquad
\mu_3\coloneq\min\{\Opt-2b',\,2(d+\ell)\} .
\end{align}

The only possible backtrackings
can occur at $b$ and $b'$,
and the respective
two decisions give four outcomes:
\begin{itemize}
\item Directly at $b$ and directly at $b'$, with probability $p\cdot p_2$. The
agent pays $b+f+b'+\ell$ to visit all vertices,
and then $\min\{d,\Opt-d\}\le d$ to go back to
$s$; hence, 
\begin{align}
\Gaf\le b+f+b'+\ell+d=\Opt-a\;.
\end{align}
\item Directly at $b$ and backtracking at $b'$, with probability
$p (1-p_2)$. The agent pays $b+f$, then 
$\Opt - b'$, and
reaches the other endpoint of $b'$, whose distances to $s$ are $d+\ell$
and $a+b+f+b'$; hence,
\begin{align}
\Gaf\le b+f+\Opt-b'+\min\{d+\ell,\,a+b+f+b'\}
=\Opt-a+\mu_2\;.
\end{align}
\item Backtracking at $b$ and directly at $b'$, with probability
$(1-p)p_3$. The agent pays 
$\Opt-b$,
and then $\min\{a+b,f+b'+\ell+d\}$ to go
back to $s$; hence,
\begin{align}
\Gaf\le \Opt-b+\min\{a+b,d+L\}\;.
\end{align}
\item Backtracking at $b$ and backtracking at $b'$, with probability
$(1-p)(1-p_3)$. The agent pays $a+d+\ell$, then
$\Opt-b'$, and reaches the near endpoint of $b'$, whose distances to $s$ are
$a+b+f$ and $b'+\ell+d$; hence,
\begin{align}
\Gaf\le a+d+\ell+\Opt-b'+\min\{a+b+f,\,b'+\ell+d\}=\Opt+a+\mu_3 .
\end{align}
\end{itemize}
Adding the four branches,
\begin{align}
    \E[\Gaf \mid \F_T] & \le \Opt-a+
    p(1-p_2)\mu_2
    +(1-p)p_3(a-b+\min\{a+b,d+L\})\\
    &\qquad+(1-p)(1-p_3)(2a+\mu_3)\;.
\end{align}
If $H=L\le a+b+d$, then $b'\le a+b+d$,
in particular $p_2=p_3=1$, so
\begin{align}
\E[\Gaf\;\vert\;\F_T]
&\le \Opt-a+(1-p)(a-b+\min\{a+b,d+L\})\\
&=d+H+pb+(1-p)(a+\min\{a+b,d+H\})\;,
\end{align}
as claimed. On the other hand,
if $H=a+b+d<L$, then we use $\min\{a+b,d+L\}= a+b$
and get
\begin{align}
    \E[\Gaf \mid \F_T] & \le \Opt +
    a(1-2p)+p(1-p_2)\,\mu_2+(1-p)(1-p_3)\,\mu_3\;.
\end{align}
Note that $\mu_2\le 2(a+b+f)$
and $\mu_3\le 2(d+\ell)$, therefore
Lemma~\ref{bound-dir} applies to
$(1-p_2)\mu_2$ and $(1-p_3)\mu_3$.
More precisely,
\begin{align}
(1-p_2)\mu_2
&\le \lambda_1\max\left\{0,\mu_2+2(b'-H-f)\right\}
\le\lambda_1\max\left\{0,L-H-2f\right\}
\le\lambda_1(L-H)\;,\\
(1-p_3)\mu_3
&\le \lambda_1\max\left\{0,\mu_3+2(b'-H-\ell)\right\}
\le\lambda_1\max\left\{0,L-H-2\ell\right\}
\le\lambda_1(L-H)\;,
\end{align}
and it follows
\begin{align}
    \E[\Gaf \mid \F_T] 
    &
    \le\Opt+a(1-2p)+\lambda_1(L-H)
    = 2H+a(1-2p)+(1+\lambda_1)(L-H)\\
    &=d+H+pb+(1-p)(a+a+b)+(1+\lambda_1)(L-H)\\
    &= d+H+pb+(1-p)(a+\min\{a+b,d+H\})
    +(1+\lambda_1)(L-H)\;.
    \qedhere
\end{align}

\end{proof}

\paragraph{Conclusion.}
In order to conclude the proof of
Lemma~\ref{lem:light-normal},
we need a final calculation that will
apply to both preceding cases.

\begin{lemma}
\label{lem:light-calculation}
Let $a,b,d,\ell\ge 0$ such that
$b,\ell\ge \frac{3}{5}d$,
and $b\le a+d+\ell$. Let $p\coloneq\pdir(a,b,d)$. Then,
\begin{align}
\kappa a+\sigma d+d+\ell+pb+(1-p)\big(a+\min\{a+b,d+\ell\}\big)
&\le (1+\lambda_1)(a+b+d+\ell)\;.
\end{align}
\end{lemma}
Before turning to the proof of
Lemma~\ref{lem:light-calculation},
let us see that Lemma~\ref{lem:light-normal}
follows from it. If $T_1<T_2$, then
since the second heaviest edge has not yet
been discovered, by Lemma~\ref{cycle-invariant-lemma}
it holds $\ell\ge b''\ge \frac{3}{5}d$
and $b\ge \frac{3}{5}d$.
Furthermore, $b\le a+d+\ell$ since the
cycle is light.
Hence, by Lemmas~\ref{lem:light-t1-less-t2}
and~\ref{lem:light-calculation},
\begin{align}
\E[\Alg\;\vert\;\F_T]
&=C+\E[\Gaf\;\vert\;\F_T]
=\kappa a+\sigma d+\E[\Gaf\;\vert\;\F_T]+\Phi_T\\
&\le \kappa a+\sigma d+d+\ell+pb+(1-p)\big(a
+\min\{a+b,d+\ell\}\big)+\Phi_T
\\&\le (1+\lambda_1)(a+b+d+\ell)+\Phi_T
=(1+\lambda_1)\Opt + \Phi_T\;.
\end{align}
If $T_2<T_1$, then 
by Lemma~\ref{cycle-invariant-lemma} it holds $b\ge \frac{3}{5}d$. Also, either
$H=a+b+d\ge \frac{3}{5}d$ or
$H=L\ge b'\ge\frac{3}{5}d$,
hence $H\ge\frac{3}{5}d$.
Furthermore, $b\le a+b+d$ and 
$b\le b'\le L$, hence $b\le H$
and certainly $b\le a+d+H$.
Therefore, we
apply Lemma~\ref{lem:light-t2-less-t1} and then Lemma~\ref{lem:light-calculation}
with $\ell=H$ and obtain
\begin{align}
\E[\Alg\;\vert\;\F_T]
&=\kappa a+\sigma d+\E[\Gaf\;\vert\;\F_T]+\Phi_T\\
&\le \kappa a+\sigma d
+d+H+pb+(1-p)\big(a+\min\{a+b,d+H\}\big)
+(1+\lambda_1)(L-H)+\Phi_T
\\&\le (1+\lambda_1)(a+b+d+H)+(1+\lambda_1)(L-H)+\Phi_T
=(1+\lambda_1)\Opt + \Phi_T\;.
\end{align}
Therefore, Lemma~\ref{lem:light-normal}
is established assuming Lemma~\ref{lem:light-calculation} which remains to be proved.

\paragraph{Proof of Lemma~\ref{lem:light-calculation}.}
Let $\LHS\coloneq \kappa a
+(1+\sigma) d+\ell+pb
+(1-p)(a+\min\{a+b,d+\ell\})$
and $\RHS\coloneq (1+\lambda_1)(a+b+d+\ell)$,
so that we need to show
$\RHS-\LHS\ge 0$.

If $p=1$, then, applying
$b,\ell\ge\frac{3}{5}d$,
\begin{align}
\RHS-\LHS
&=\left(1+\lambda_1\right)(a+b+d+\ell)
-\kappa a
-(1+\sigma) d-\ell-b\\
&=(1+\lambda_1-\kappa)a
+\lambda_1 b
+(\lambda_1-\sigma)d+\lambda_1\ell\\
&\ge
\left(1+\lambda_1-\kappa\right)a
+\left(\frac{11}{5}\lambda_1-\sigma\right)d
\overset{\text{\eqref{eq:15}}}{\ge} 0\;.
\end{align}
If $p<1$, then let $x\coloneq b-d-a$,
hence $p=\frac{a}{2x}$
and $b\le a+d+\ell$ implies $x\le \ell$.
Also recall that
$c=\frac{16\lambda_1-5\sigma}{3}$.
Then, applying $\ell\ge\frac{3}{5}d$,
\begin{align}
\RHS-\LHS
&=\left(1+\lambda_1\right)(2a+2d+\ell+x)
-\kappa a
-(1+\sigma)d-\ell-\frac{a}{2x}(a+d+x)\\
&\qquad-\left(1-\frac{a}{2x}\right)\big(a+d+\min\{2a+x,\ell\}\big)\\
&=
\left(\frac{1}{2}+2\lambda_1-\kappa\right)a
+(2\lambda_1-\sigma)d
+\lambda_1\ell
+(1+\lambda_1)x
-\left(1-\frac{a}{2x}\right)\min\{2a+x,\ell\}\\
&\overset{\text{\eqref{eq:15}}}{\ge} 
\left(\frac{1}{2}+2\lambda_1-\kappa\right)a
+\left(c-\lambda_1\right)\ell
+(1+\lambda_1)x
-\left(1-\frac{a}{2x}\right)\min\{2a+x,\ell\}\;.
\label{eq:12}
\end{align}
For fixed values of $a$
and $x$, the expression~\eqref{eq:12}
as a function of $\ell$ is affine
for $x\le \ell\le 2a+x$.
Since due to~\eqref{eq:15}
it holds $c-\lambda_1\ge 0$,
it is also
increasing
for $\ell\ge 2a+x$. Therefore, its minimum
for $\ell\ge x$ is attained either for $\ell=x$
or for $\ell=2a+x$. For $\ell=x$ we have
\begin{align}
\RHS-\LHS
&\ge
\left(\frac{1}{2}+2\lambda_1-\kappa\right)a
+\left(c-\lambda_1\right)x
+(1+\lambda_1)x
-\left(1-\frac{a}{2x}\right)x\\
&=
\left(1+2\lambda_1-\kappa\right)a
+cx
\overset{\text{\eqref{eq:15}}}{\ge} 0\;.
\end{align}
For $\ell=2a+x$, using the AM--GM inequality,
\begin{align}
\RHS-\LHS
&\ge
\left(\frac{1}{2}+2\lambda_1-\kappa\right)a
+\left(c-\lambda_1\right)
(2a+x)
+(1+\lambda_1)x
-\left(1-\frac{a}{2x}\right)(2a+x)\\
&=\left(-1+2c-\kappa\right)a
+ cx + \frac{a^2}{x}
\ge\big(2c+2\sqrt{c}-1-\kappa\big)a
\overset{\text{\eqref{eq:15}}}{\ge} 0\;.
\end{align}
This concludes the proofs of Lemma~\ref{lem:light-calculation} and Lemma~\ref{lem:light-normal}.
\end{proof}

\subsection*{Proof of Proposition~\ref{prop2}}

If the cycle $\Lambda$ is such
that $T=0$, then the statement
follows directly from Lemma~\ref{lem:light-border}.
If the cycle is such that $T>0$,
then by Lemma~\ref{lem:light-normal}
and equation~\eqref{eq:martingale-expectation},
\begin{align}
\E \Alg=\E\Big[
\E\left[\Alg\;\vert\;\F_T\right]\Big]
\le (1+\lambda_1)\Opt+\E\Phi_T
\le (1+\lambda_1)\Opt\;.
\end{align}

\subsection*{Proof of Theorem~\ref{thm:main}}

Immediately from
Propositions~\ref{prop1}
and~\ref{prop2}.\qed

\section{Proof of Lemma~\ref{lem:lower-bound}}

\begin{figure}[t]
  \centering
  \begin{tikzpicture}[scale=1.1]
    \def\R{2.2}
    \draw[epath] (90:\R) arc (90:205:\R);
    \draw[thick, red] (205:\R) arc (205:265:\R);
    \draw[very thick, blue!75!black, densely dashed] (265:\R) arc (265:385:\R);
    \draw[thick, red] (25:\R) arc (25:90:\R);
    \draw[|-|, thick] (90:2.75) arc (90:205:2.75);
    \node[cur] (s) at (90:\R) {$s$};
    \node[cur] (v1) at (122:\R) {};
    \node[cur] (vk) at (173:\R) {};
    \node[cur] (v) at (205:\R) {$v$};
    \node[vertex] (u1) at (265:\R) {};
    \node[vertex] (u2) at (25:\R) {};
    \node[cost] at (106:1.62) {$\frac{1}{2n}$};
    \node[cost] at (189:1.62) {$\frac{1}{2n}$};
    \node[cost] at (147.5:2.75) {$a = 1$};
    \node[cost, anchor=north east] at (235:2.35) {$b = 1 + x$};
    \node[cost, anchor=north west] at (-35:2.35) {$b' = (1+\alpha)(2+x) + \frac{1}{n}$};
    \node[cost, anchor=south west] at (57.5:2.35) {$d = \frac{1}{n}$};
  \end{tikzpicture}
  \caption{The cycle from Lemma~\ref{lem:lower-bound} when the agent reaches $v$. The path from $s$ to $v$ consists of $2n$ edges of weight $\frac{1}{2n}$.}
  \label{fig:lower-bound}
\end{figure}
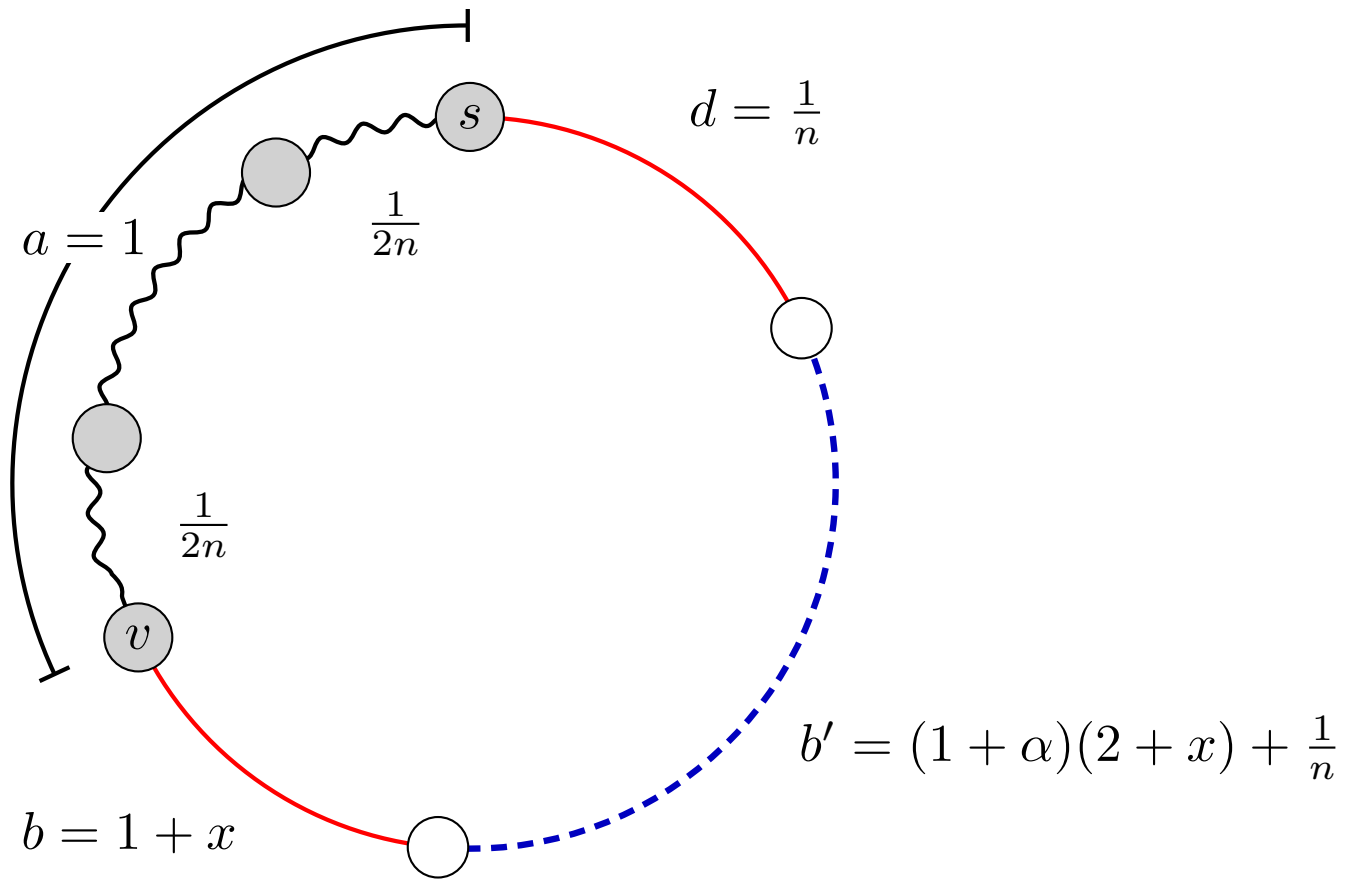

Let $\alpha>0$ and $x>\alpha$ and choose a positive
integer $n$ such that
$x>\alpha+\frac{1}{n}$.
We define the cycle with the following edges
in order starting from $s$ (see Figure~\ref{fig:lower-bound}):
\begin{itemize}
\item A sequence of $2n$ edges, each of weight $1/(2n)$.
\item One edge of weight $1+x$.
\item One edge of weight $(1+\alpha)(2+x)+\frac{1}{n}$.
\item One edge of weight $\frac{1}{n}$.
\end{itemize}

Consider the execution of
$\RHAlg_{\alpha}$ on this cycle.
Clearly, the agent moves directly along the sequence of $2n$ edges until it discovers the edge with weight $1 + x$. The state at that time is given by $C = a = 1, d = \frac{1}{n}$ and $b = 1 + x$,  while the remaining invisible edge has weight $b' = (1+\alpha)(2 + x ) + \frac{1}{n}$. Since $b' > a + b + d$, the edge $b'$ is heavy, which gives $\Opt = 2(a + b + d)$. Let $p = \pdir(a, b, d)=\frac{\alpha}{\left(x-\frac{1}{n}\right)}$
and note that $x>\alpha+1/n$ ensures $0< p<1$.

If the agent goes directly, then the probability
of going directly at the next (heavy) edge\footnote{Since this is the last discovered edge, in principle the agent has full
information at this point and can lower its cost
by backtracking. The algorithm
$\RHAlg_{\alpha}$ is defined not to do that.
In any case, inserting a 0 edge
between $b'$ and $\frac{1}{n}$ prevents
the agent from exploiting this.}
will be $\pdir(a+b,b',d)=\pdir\left(2+x,(1+\alpha)(2+x)+\frac{1}{n},\frac{1}{n}\right)=1$.
In that case the total cost is
$\Alg=a+b+b'+d=\Opt+\alpha(2+x)$. If the agent
backtracks, since both endpoints
of the heavy edge remain unvisited,
after returning to $s$ the agent needs to
incur at least $\Opt$ for a total cost
of at least $\Opt+2$.
Therefore,
\begin{align}
\E[\Alg]&\ge \Opt
+p\cdot \alpha(2+x)+(1-p)\cdot 2
=\Opt+2+p(2(\alpha-1)+\alpha x)
\end{align}
and
\begin{align}
\frac{\E[\Alg]}{\Opt}
&\ge 1+\frac{2+p(2(\alpha-1)+\alpha x)}{\Opt}
=1+\frac{2+\frac{2\alpha(\alpha-1)+\alpha^2 x}{(x-1/n)}}{2(2+x+1/n)}\;.
\end{align}
Taking $n\to\infty$, for every $\epsilon>0$
there exists a cycle with competitive ratio
at least
$1+h(x)-\epsilon$
for $h(x) \coloneq \frac{2+\alpha^2+\frac{2\alpha(\alpha-1)}{x}}{2(2 + x)}$.

Now choosing $x\to\alpha^+$ we see
that there exist cycles that achieve a competitive
ratio of 1+$h(\alpha)-\epsilon=1+\alpha/2-\epsilon$. Furthermore, for $\alpha<\sqrt{3}-1$ it can be checked
that $x^*(\alpha)\coloneq \frac{2\sqrt{\alpha(1-\alpha)}}{\sqrt{2+\alpha}-\sqrt{\alpha(1-\alpha)}}$
satisfies $x^*(\alpha)>\alpha$
and 
\begin{align}
    h(x^*)&=
    \frac{2+\alpha^2-\frac{2\alpha(1-\alpha)}{x^*}}{2(2+x^*)}
    =\frac{2+\alpha^2-\sqrt{\alpha(1-\alpha)}\left(\sqrt{2+\alpha}-\sqrt{\alpha(1-\alpha)}\right)}
    {\frac{4\sqrt{2+\alpha}}{\sqrt{2+\alpha}-\sqrt{\alpha(1-\alpha)}}}
    \\&=\frac{1}{4}\left(\sqrt{2+\alpha}-\sqrt{\alpha(1-\alpha}\right)
    \cdot\frac{2+\alpha-\sqrt{\alpha(1-\alpha)}\sqrt{2+\alpha}}{\sqrt{2+\alpha}}
    =\frac{1}{4}\left(\sqrt{2+\alpha}-\sqrt{\alpha(1-\alpha)}\right)^2
    \;.
\end{align}
Therefore, there is a cycle with
competitive ratio at least $1+h(x^*)-\epsilon$.
\qed

\appendix

\section{Well-definedness of $\lambda_0,\sigma_0,\kappa_0$}
\label{sec:lam-well-defined}

Let $z\coloneq 4\sqrt{\lambda_0}$, then
$\sigma_0=\frac{z^2}{5}-\frac{3}{10}$,
$\kappa_0=\frac{z^2}{4}+\frac{z}{2}-\frac{5}{4}$ and~\eqref{eq:04} 
after squaring both sides and rearranging
becomes
\begin{align}
P(z)\coloneq\frac{3z^4+156z^3-134z^2-404z-197}{80}=0\;.
\end{align}
By Descartes's rule of signs, there is a 
unique positive $z$ such that $P(z)=0$.
It is then straightforward to check that this $z$
determines $\lambda_0,\sigma_0,\kappa_0$ which satisfy
\eqref{eq:03}--\eqref{eq:04}.

\bibliographystyle{alpha}
\bibliography{references}
\end{document}